# Three-Dimensional High-Sensitivity Ultrasound Microvascular Imaging for Assessment of Finger-Joint Synovitis in Suspected Inflammatory Arthritis

Lijie Huang[a], Tao Wu[a], Lydia J. Bardwell Speltz[a], U-Wai Lok[a], Jingke Zhang[a], Kate M. Knoll[a], Dawn M. Boynton[a], Jingyi Yin[a], Ryan M. DeRuiter[a], Yanzhe Zhao[a], Kaipeng Ji[a], Yue Yu[b], Katrina N. Glazebrook[a], John M. Davis III[c], Kerry Wright[c], Gavin A. McKenzie[a], Chengwu Huang[a,*] and Shigao Chen[a]

[a]Department of Radiology, Mayo Clinic, Rochester, MN USA

[b]Department of AI & Informatics, Mayo Clinic, Jacksonville, FL USA

[c]Division of Rheumatology, Mayo Clinic, Rochester, MN USA

Chengwu Huang and Shigao Chen are co-senior authors.

***Corresponding Author:**

**Dr. Chengwu Huang**

Department of Radiology

Mayo Clinic

200 First Street SW

Rochester, MN 55905, USA

Email: Huang.Chengwu@mayo.edu

# Abstract

**Objective:** To evaluate three-dimensional high-sensitivity ultrasound microvascular imaging (HUMI) for joint-level assessment of finger-joint synovitis using contrast-enhanced MRI (CE-MRI) as the imaging reference.

**Methods:** This prospective study included 152 finger joints from 38 participants with suspected or confirmed inflammatory arthritis who underwent paired ultrasound and CE-MRI within one week. The second and third metacarpophalangeal and proximal interphalangeal joints of the dominant hand were evaluated. B-mode, power Doppler, plane-by-plane HUMI (PbP), and continuous-scan HUMI (Cont) were scored on a 0-3 scale by two radiologists. Associations between ultrasound and CE-MRI synovitis scores were assessed using Spearman correlation. Receiver operating characteristic (ROC) analysis was used to evaluate the ability of ultrasound scores in distinguishing between CE-MRI-defined synovitis severity categories (score 0 vs. 1-3 and 0-1 vs. 2-3). Inter-reader reproducibility was assessed using intraclass correlation coefficients.

**Results:** HUMI scores showed stronger correlations with CE-MRI synovitis grades than power Doppler scores for both readers. For the primary reader, Spearman correlation coefficient $\rho$ was 0.50 for PbP HUMI, 0.43 for Cont HUMI, and 0.15 for power Doppler; corresponding values for the second reader were 0.50, 0.48, and 0.24. HUMI-based scores also demonstrated higher AUCs than power Doppler. PbP HUMI achieved AUCs of 0.735 and 0.875 for CE-MRI score 0 vs. 1-3 and 0-1 vs. 2-3, respectively. Inter-reader reproducibility was higher for HUMI (PbP: 0.825, Cont: 0.771) than for B-mode (0.297) or power Doppler (0.585).

**Conclusion:** Three-dimensional HUMI demonstrated stronger associations with CE-MRI-defined finger-joint synovitis severity and higher reproducibility than conventional power Doppler.

# Introduction

Pain, swelling, or stiffness in the small joints of hand is a common indication for imaging evaluation in suspected inflammatory arthritis, but these symptoms are nonspecific and may occur in inflammatory, crystalline, or degenerative arthritis. Joint-level imaging is therefore important for identifying and grading active synovitis, and contrast-enhanced magnetic resonance imaging (CE-MRI) provides a clinically useful reference for synovial inflammation [1-9]. Although developed primarily in rheumatoid arthritis, the Outcome Measures in Rheumatology (OMERACT) Rheumatoid Arthritis Magnetic Resonance Imaging Score (RAMRIS) system and European Alliance of Associations for Rheumatology (EULAR)-OMERACT MRI reference atlases provide a structured semiquantitative framework for defining and grading synovitis and related inflammatory findings[5-7].

Musculoskeletal ultrasound is attractive for suspected inflammatory arthritis because it is easily accessible, dynamic, cost-effective, and feasible for repeated small-joint assessment without ionizing radiation. The EULAR-OMERACT ultrasound task force standardized ultrasound synovitis scoring by integrating grey-scale synovial hypertrophy and Doppler vascular signal [10, 11]. Despite its clinical value, conventional power Doppler has limited sensitivity for detecting slow or weak synovial microvascular flow, particularly in mild or clinically equivocal presentations [12-14].

Ultrasound microvascular imaging (UMI) techniques, including superb microvascular imaging and ultrafast Doppler-based approaches, were developed to improve visualization of slow blood flow by better separation of tissue clutter from blood-flow signal [15-19]. In RA and inflammatory arthritis, UMI has shown higher sensitivity than conventional power Doppler for detecting synovial vascularity [20-26]. However, most prior musculoskeletal microvascular imaging studies have focused on two-dimensional imaging, although synovitis and vascular signals may vary across the joint volume. Three-dimensional (3D) ultrasound strategies may address this limitation by providing more comprehensive elevational sampling, and prior work has shown the feasibility of volumetric ultrasound in RA and human finger-joint imaging [27-32].

In this prospective study, we implemented 3D high-sensitivity ultrasound microvascular imaging (HUMI) for finger-joint assessment using a high-frequency linear probe with controlled elevational translation. We evaluated two acquisition strategies, plane-by-plane and continuous-scan, and compared these approaches with B-mode and power Doppler in a heterogeneous hand-imaging cohort. All ultrasound modalities were scored semiquantitatively at the joint level by two radiologists and compared with CE-MRI synovitis scores. We assessed associations between ultrasound scores and CE-MRI synovitis severity, classification performance for CE-MRI-defined synovitis categories using single-modality and B-mode plus vascular fusion scores, and inter-reader reproducibility. We hypothesized that HUMI would show stronger associations with CE-MRI-defined synovitis severity, better differentiation of synovitis severity categories, and higher inter-reader reproducibility than conventional power Doppler.

# Materials and Methods

## Study Population and Ethical Approval

This prospective imaging study was approved by the Institutional Review Board (IRB) of Mayo Clinic, and all participants provided written informed consent before study. Adult participants older than 18 years were enrolled between November 2019 and October 2023 after referral for suspected inflammatory arthritis or suspected inflammatory synovitis involving the hand.

Participants were eligible if they underwent both ultrasound and CE-MRI within one week and had the prespecified target joints available for joint-level multimodal scoring. Exclusion criteria included absence of CE-MRI, incomplete or technically failed CE-MRI, or inability to complete the ultrasound examination. Participants without valid paired ultrasound and CE-MRI data were excluded before the final analysis.

Forty-six participants were initially enrolled. Six participants did not complete ultrasound imaging, and two additional participants who underwent ultrasound had no available CE-MRI result. The final paired ultrasound/CE-MRI cohort therefore included 38 participants. Four target joints were evaluated in each participant: the second and third metacarpophalangeal (MCP) joints and the second and third proximal interphalangeal (PIP) joints of the dominant hand. This yielded a total of 152 joint-level observations.

The final cohort represented a clinically heterogeneous hand-imaging referral population. Demographic, clinical, laboratory, diagnostic, and CE-MRI activity characteristics are summarized in Table 1.

## Ultrasound Data Acquisition and Processing

Clinical B-mode and power Doppler ultrasound were acquired using a LOGIQ E10 ultrasound system (GE HealthCare, Chicago, IL, USA) with an L8-18i high-frequency linear transducer (14 MHz center frequency). B-mode imaging used the musculoskeletal superficial preset (MSK Sup) and power Doppler used the clinical small-joint musculoskeletal Doppler preset. Dynamic cine sweeps were acquired for each target joint and later reviewed by two radiologists for semiquantitative scoring. B-mode cine images were used to assess synovial hypertrophy and structural synovitis-related abnormalities, whereas power Doppler cine images were used to assess visible synovial vascular signals. No ultrasound contrast agent was administered.

High-sensitivity ultrasound microvascular imaging (HUMI) was acquired using a Vantage 256 ultrasound platform (Verasonics Inc., Kirkland, WA) with an L22-14vX linear-array transducer (15.6 MHz center frequency; Verasonics Inc., Kirkland, WA). The transducer was mounted on a motorized translation stage (Thorlabs Inc., Newton, NJ) to enable controlled volumetric scanning across each finger joint. Two HUMI acquisition strategies were evaluated: PbP HUMI and Cont HUMI.

For PbP HUMI (Figure 2a), the probe paused at 20 discrete elevational positions to perform high-quality two-dimensional plane-wave imaging and acquire data at each position. The elevational step size between adjacent probe positions was 0.3 mm, resulting in a total elevational coverage of approximately 6 mm. At each position, 28-angle plane-wave compounding was performed over $\pm 13.5°$, with a post-compounded frame rate of 600 Hz and 200 frames per ensemble, corresponding to an acquisition time of approximately 0.33 s per plane. Each beamformed and compounded IQ dataset was processed independently using adaptive local singular value decomposition (SVD) clutter filtering [33] to generate a two-dimensional microvascular power Doppler slice. The resulting slices were stacked according to elevational position to form a three-dimensional PbP HUMI volume.

For Cont HUMI (Figure 2b), the probe translated smoothly across the joint at 1.07 mm/s along elevational direction, while plane-wave imaging data were continuously acquired during probe translation. 14-angle plane waves from -9° to -3° and from +3° to +9°, with 1° increments, were transmitted at a frame rate of 500 Hz. A total of 2,800 beamformed and compounded IQ frames were collected within approximately 5.6 s, corresponding to a total elevational translation distance of approximately 6 mm. The compounded IQ data was processed using a sliding temporal window of 60 frames with a step size of 20 frames, corresponding to an overlap of 40 frames between adjacent windows. This process generated 138 overlapping data ensembles. Each data ensemble was processed independently using adaptive local SVD clutter filtering [33] to produce a two-dimensional microvascular power Doppler slice. A total of 138 power Doppler slices were obtained, with an elevational spacing of approximately 0.043 mm between adjacent slices. The resulting slices were sequentially assembled to form a three-dimensional Cont HUMI volume.

## CE-MRI Acquisition and Reference Scoring

CE-MRI was performed within one week of ultrasound and served as the imaging reference for joint-level synovitis. MRI examinations were performed at 1.5 or 3 Tesla using a dedicated hand/wrist surface coil. The MRI protocol included axial and coronal T1 and T2 fat-saturated images followed by post-gadolinium contrast enhanced Spoiled Gradient Echo (SPGR) images at 3-4 mm slice thickness

CE-MRI studies were interpreted by a radiologist with 16 years of experience, who was blinded to the ultrasound findings and clinical information. Synovitis severity was scored for each target joint using a RAMRIS-based 0-3 semiquantitative scale [5], where 0 indicated no synovitis, 1 mild synovitis, 2 moderate synovitis, and 3 severe synovitis. These CE-MRI synovitis scores were used as the reference for correlation and classification analyses.

## Ultrasound Image Scoring and Fusion Scores

Two radiologists with subspecialty practices in ultrasound, having 16 and 10 years of experience, independently scored the sonographic images. Both readers were blinded to CE-MRI results, clinical information, and each other's scores. Before image scoring, both readers completed internal training to ensure familiarity with the EULAR-OMERACT ultrasound synovitis scoring framework [10, 11], which was used for grading.

Four ultrasound modalities were scored at the joint level: B-mode, power Doppler, PbP HUMI, and Cont HUMI. Each modality was scored using a semiquantitative 0-3 scale to enable joint-level comparison with CE-MRI, where 0 indicated no abnormality or no visible synovial signal, 1 mild abnormality, 2 moderate abnormality, and 3 severe abnormality. For vascular modalities, including power Doppler, PbP HUMI, and Cont HUMI, the score reflected the degree of visible vascular signal within the synovial hypertrophy or synovial region; vascular signal outside this region was not included in scoring. For B-mode, the score reflected the degree of synovial hypertrophy or structural synovitis-related abnormality.

Three fusion scores were constructed to evaluate combined structural-plus-vascular assessment for B-mode+Power, B-mode+PbP, and B-mode+Cont, by taking the the maximum of the B-mode score and the corresponding vascular score for each joint. This maximum-score rule was used as an operational structural-plus-vascular fusion method to compare conventional Doppler and HUMI-derived vascular components on the same 0-3 scale [10].

## Inter-Reader Reproducibility

Inter-reader reproducibility was assessed by comparing scores assigned by the two ultrasound readers for the same joints and modalities and was assessed using intraclass correlation coefficient (ICC). ICC(2,1), a two-way random-effects, absolute-agreement, single-measure ICC, was used, with 95% confidence intervals derived from the F distribution [34, 35]. A two-sided p value $< 0.05$ was considered statistically significant.

## Statistical Analysis

Statistical analyses were performed in MATLAB (MathWorks, Natick, MA, USA). Analyses were performed at the joint level, with CE-MRI synovitis score used as the reference standard. Associations between ultrasound scores and CE-MRI scores were assessed using Spearman correlation. CE-MRI-positive synovitis was defined as non-zero CE-MRI scores i.e., CE-MRI scores of 1-3. Moderate-to-severe synovitis was defined as CE-MRI scores of 2-3. Diagnostic performance was assessed using receiver operating characteristic (ROC) analysis, and areas under the ROC curve (AUCs) were calculated for single ultrasound modalities and B-mode-based fusion scores. AUC point estimates were reported for each modality and classification threshold.

# Results

The final analysis included 38 participants and a total of 152 joint-level observations across the second and third MCP and PIP joints of the dominant hand (Figure 1; Table 1).

## Ultrasound Images Across CE-MRI Synovitis Grades

Representative matched examples showed increasing HUMI microvascular signal across CE-MRI synovitis grades (Figure 3). PbP HUMI scores increased from 0 to 3 in these four examples, in good agreement with CE-MRI scores. In contrast, conventional power Doppler showed lower vascular scores in the same CE-MRI-positive joints. These representative examples illustrate that HUMI can detect synovial microvascularity with higher sensitivity than conventional power Doppler imaging.

## Association Between Ultrasound with CE-MRI Scores

Joint-level ultrasound scores showed modality-dependent correlation with CE-MRI synovitis scores (Figure 4). For the primary reader, B-mode score was moderately correlated with CE-MRI score ($\rho = 0.41$, $p < 0.0001$), whereas power Doppler showed weak, non-significant correlation ($\rho = 0.15$, $p = 0.07$). HUMI-derived scores showed stronger correlation with CE-MRI scores, with the highest correlation observed for PbP HUMI ($\rho = 0.50$, $p < 0.0001$), followed by Cont HUMI ($\rho = 0.43$, $p < 0.0001$).

For the second reader, HUMI scores again showed the strongest association with CE-MRI grades. Scores of B-mode and power Doppler were both weakly but significantly correlated with CE-MRI synovitis grades ($\rho = 0.24$, $p = 0.002$ and $\rho = 0.24$, $p = 0.003$, respectively). In contrast, PbP HUMI and Cont HUMI demonstrated higher correlations with synovitis scores provided by CE-MRI ($\rho = 0.50$ and $\rho = 0.48$, respectively; both $p < 0.0001$). Thus, for both readers, HUMI-derived vascular scoring consistently provided stronger joint-level alignment with CE-MRI synovitis severity than that of conventional power Doppler.

## Differences of Ultrasound Scores Among CE-MRI Synovitis Categories

Ultrasound scores were compared across CE-MRI-defined synovitis categories (Figure 5). PbP HUMI and Cont HUMI showed significantly higher scores in CE-MRI-positive joints (i.e., CE-MRI scores of 1-3) than CE-MRI-negative joints (i.e., CE-MRI score of 0) for both readers (Figs. 5a and 5c). B-mode scores were significantly different between these two synovitis categories (i.e., CE-MRI score of 0 vs. 1-3) for the primary reader but not the second reader, whereas power Doppler scores did not differ significantly between groups for either reader.

For comparison between none-to-mild and moderate-to-severe synovitis, defined as CE-MRI score 0-1 versus 2-3, all four ultrasound modalities showed significant differences between groups for both readers (Figs. 5b and 5d). These findings indicate more consistent differences of HUMI scores between CE-MRI-negative and CE-MRI-positive synovitis at the joint level compared with scores obtained by conventional B-mode and power Doppler imaging.

## ROC analysis for CE-MRI-Defined Synovitis Categories

ROC analysis showed that HUMI-based scores outperformed conventional power Doppler in discriminating between CE-MRI-defined synovitis categories (Figure 6). For the primary reader, B-mode+PbP achieved the highest AUC for detecting CE-MRI-positive synovitis from CE-MRI-negative synovitis (CE-MRI 1-3 vs 0; AUC = 0.764), followed by B-mode+Cont (AUC = 0.759), PbP HUMI alone (AUC = 0.735), and Cont HUMI alone (AUC = 0.709), as shown in Figure 6a. Conventional power Doppler alone had an AUC of 0.504, and B-mode+Power had an AUC of 0.611.

For detecting moderate-to-severe synovitis (CE-MRI 2-3 vs. 0-1), the HUMI scoring by the primary reader showed the best performance (Figure 6b). B-mode+PbP had the highest AUC (0.877), closely followed by PbP HUMI alone (AUC = 0.875) and B-mode+Cont (AUC = 0.822). In contrast, B-mode+Power had an AUC of 0.747, and power Doppler alone had an AUC of 0.702.

For the second reader, HUMI-derived scores also performed better than conventional Doppler-based scores in differentiating CE-MRI categories, although the relative benefit of adding B-mode varied. For identifying CE-MRI-positive synovitis, as shown in Figure 6c, PbP HUMI (AUC = 0.732) and Cont HUMI (AUC = 0.725) exceeded the performance of power Doppler (AUC = 0.567) and B-mode+Power (AUC = 0.525). For detecting moderate-to-severe synovitis, as shown in Figure 6d, PbP HUMI achieved the highest AUC (0.868), followed by Cont HUMI (AUC = 0.803), B-mode+PbP (AUC = 0.801), and B-mode+Cont (AUC = 0.780). These findings indicate that HUMI, particularly PbP HUMI, improved performance of distinguishing between CE-MRI-defined synovitis categories compared with conventional B-mode and power Doppler imaging.

## Inter-Reader Reproducibility

Inter-reader agreement varied across ultrasound modalities. B-mode showed poor inter-reader reproducibility (ICC = 0.297; 95% CI, -0.065 to 0.561), whereas power Doppler showed moderate agreement (ICC = 0.585; 95% CI, 0.472 to 0.680). HUMI-derived vascular scores showed stronger inter-reader reproducibility, with the highest ICC for PbP HUMI (ICC = 0.825; 95% CI, 0.761 to 0.873), followed by Cont HUMI (ICC = 0.771; 95% CI, 0.693 to 0.831).

# Discussion

In this prospective cohort of patients referred for suspected or confirmed inflammatory arthritis, three-dimensional high-sensitivity ultrasound microvascular imaging (HUMI) showed stronger joint-level correlation with CE-MRI-defined synovitis findings than conventional power Doppler. Across correlation, group-difference, ROC, and reproducibility analyses, HUMI-derived scores, particularly plane-by-plane HUMI (PbP HUMI), outperformed conventional power Doppler. These findings suggest that HUMI provides a more sensitive and reproducible ultrasound-based assessment of synovial microvascularity in small finger joints, particularly for differentiating CE-MRI-negative from CE-MRI-positive synovitis (score 0 vs. 1–3), where conventional power Doppler showed limited score separation and lower ROC performance (Figs. 5 and 6).

These findings are clinically relevant because hand synovitis is often evaluated in diagnostically heterogeneous referral populations, where symptoms may reflect inflammatory, degenerative, or indeterminate disease [8, 36]. In this setting, final patient-level diagnosis is an imperfect reference for validating an imaging biomarker of synovitis, because inflammatory activity may vary across individual joints. By directly comparing ultrasound and CE-MRI scores in the same target joints, this study focused on joint-level inflammatory activity rather than patient-level diagnostic labels, thereby reducing the mismatch between diagnosis-level classification and joint-level inflammation. B-mode and HUMI provided complementary information: B-mode captured structural abnormalities such as synovial hypertrophy [11, 36], whereas HUMI characterized synovial vascularity and showed higher inter-reader reproducibility. Among the two HUMI strategies, PbP HUMI showed slightly better performance, which may reflect higher image quality from discrete plane-by-plane acquisition, while Cont HUMI may offer a more workflow-efficient approach for volumetric coverage.

Several limitations should be acknowledged. First, the sample size was modest and the study was conducted in a single-center cohort. The results should therefore be considered exploratory and require validation in larger, independent cohorts. Second, the cohort was intentionally heterogeneous and included patients with suspected and confirmed RA. This reflects a real-world referral population, but it limits disease-specific analyses. Subgroup analyses based on final clinical diagnosis, serological status, disease duration, or inflammatory activity were not sufficiently powered. Third, CE-MRI was used as the joint-level imaging reference, but MRI scoring frameworks such as RAMRIS were primarily developed for RA [5]. Their use in a broader suspected inflammatory arthritis cohort is reasonable for synovitis grading but remains an extrapolation. In addition, only four dominant-hand target joints (the second and third MCP and PIP joints) were assessed in this study. This focused design facilitated direct joint-level comparisons across imaging modalities but did not capture the full burden of disease in hand, wrist, tendon or other joints. Moreover, HUMI analysis relied on offline data processing and scoring, rather than real-time clinical implementation. The current study evaluated semiquantitative 0-3 scoring rather than fully quantitative volumetric vascular biomarkers.

Future work may include validation of current findings in larger multicenter studies and in clinically relevant subgroups, such as untreated early inflammatory arthritis, established RA, seronegative inflammatory arthritis, and non-inflammatory or degenerative presentations. Standardized acquisition and processing protocols are needed to better compare PbP and Cont HUMI and to facilitate broader adoption of the technique. Automated or quantitative three-dimensional vascular metrics may further improve reproducibility and disease assessment. Longitudinal studies are also warranted to test whether HUMI-detected microvascularity provides value for monitoring disease activity, assessing treatment response, or predicting disease progression.

# Conclusion

In conclusion, HUMI provided a sensitive and reproducible imaging approach for visualization and assessment of synovial microvascularity. In a heterogeneous hand-imaging cohort, HUMI demonstrated stronger joint-level associations with CE-MRI synovitis grades, and improved differentiation of CE-MRI-defined synovitis severity groups, and higher reproducibility than conventional power Doppler imaging. These findings support the potential utility of HUMI as a promising noninvasive, contrast-free ultrasound approach for joint-level inflammatory assessment in suspected inflammatory arthritis.

# Acknowledgments

**Funding Source**

This study was supported in part by the National Institute of Arthritis and Musculoskeletal and Skin Diseases of the National Institutes of Health under Award Number R21AR076028. The content is solely the responsibility of the authors and does not necessarily represent the official views of the National Institutes of Health.

**Author Contributions**

Lijie Huang: Formal analysis, data curation, visualization, and writing—original draft. Lydia J. Bardwell Speltz, Jingke Zhang, U-Wai Lok, Kate M. Knoll, and Dawn M. Boynton: Investigation, data acquisition, and writing—review and editing. Tao Wu and Gavin A. McKenzie: Investigation, validation, image interpretation, and writing—review and editing. Jingyi Yin, Ryan M. DeRuiter, Yanzhe Zhao, and Kaipeng Ji: Writing—review and editing. Yue Yu: Formal analysis and writing—review and editing. Katrina N. Glazebrook, John M. Davis III, and Kerry Wright: Clinical interpretation and writing—review and editing. Chengwu Huang and Shigao Chen: Conceptualization, methodology, supervision, funding acquisition, and writing—review and editing. All authors read and approved the final manuscript.

**Conflict of Interest Statement**

The Mayo Clinic and some of the authors (C.H. and S.C.) have issued patents and pending patent applications related to the technologies referenced in this publication. John M. Davis III reports research grant support from Pfizer and a know-how licensing agreement with Rheumasense.

**Data Availability Statement**

The datasets generated or analyzed during this study are not publicly available because of participant privacy and institutional data-use restrictions.

## Ethics Approval and Informed Consent

This prospective study was approved by the Institutional Review Board of Mayo Clinic (IRB 18-006446). All participants provided written informed consent before participation.

# Figure

**Figure 1.** Study flow for the paired ultrasound/CE-MRI cohort. Participants with valid paired ultrasound and CE-MRI examinations were included in the final joint-level analysis. Four target joints were evaluated in each participant: the second MCP, third MCP, second PIP, and third PIP joints of the dominant hand. CE-MRI = contrast-enhanced MRI; MCP = metacarpophalangeal; PIP = proximal interphalangeal; US = ultrasound.

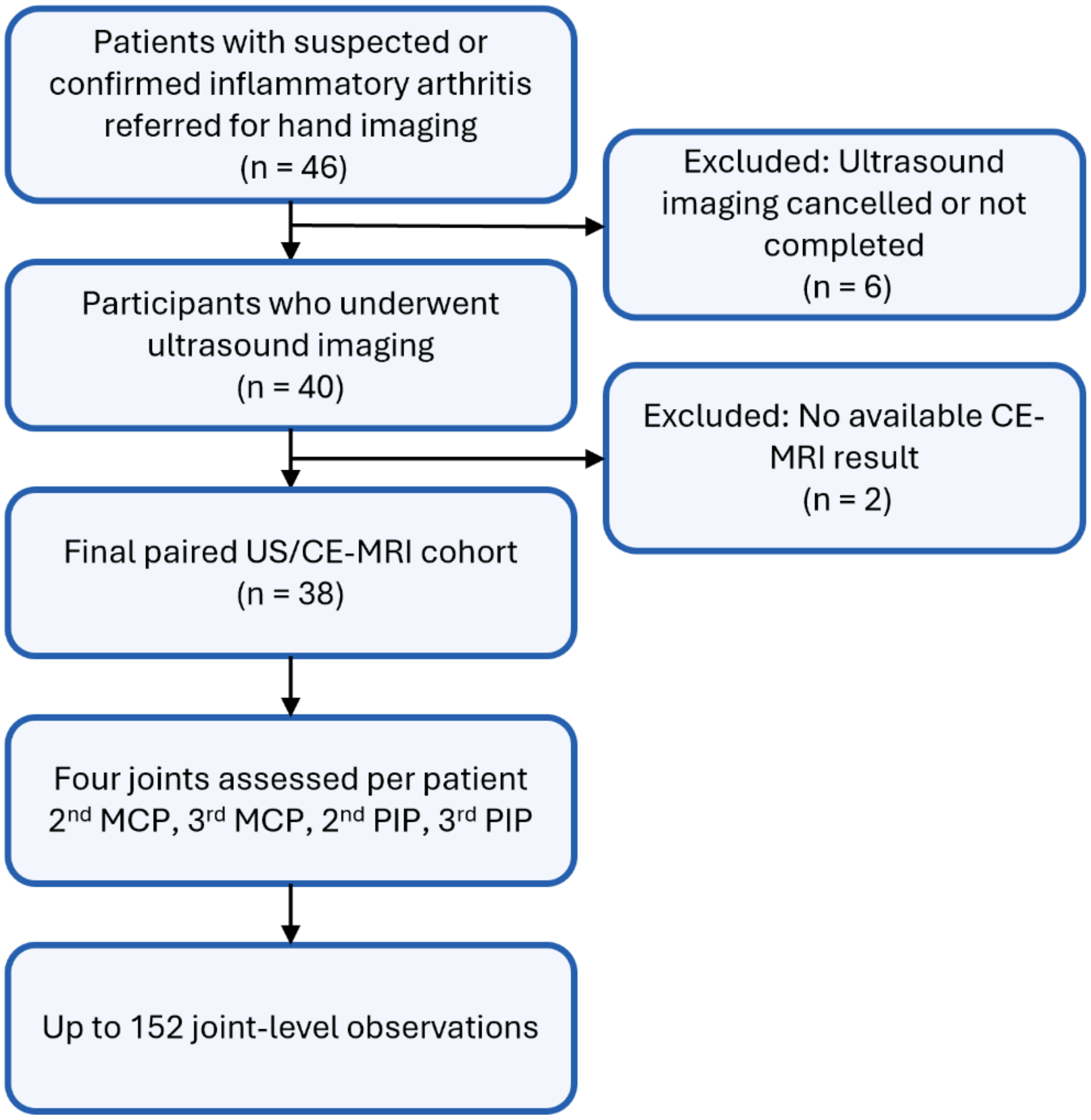

**Figure 2.** Ultrasound acquisition, CE-MRI reference scoring, and joint-level analysis workflow. Conventional B-mode and power Doppler cine images were acquired for each target joint, and HUMI was acquired using two three-dimensional scanning strategies: PbP HUMI and Cont HUMI. Ultrasound scores were assigned independently by two radiologists and compared with CE-MRI synovitis scores at the same joint level. CE-MRI = contrast-enhanced MRI; HUMI = high-sensitivity ultrasound microvascular imaging.

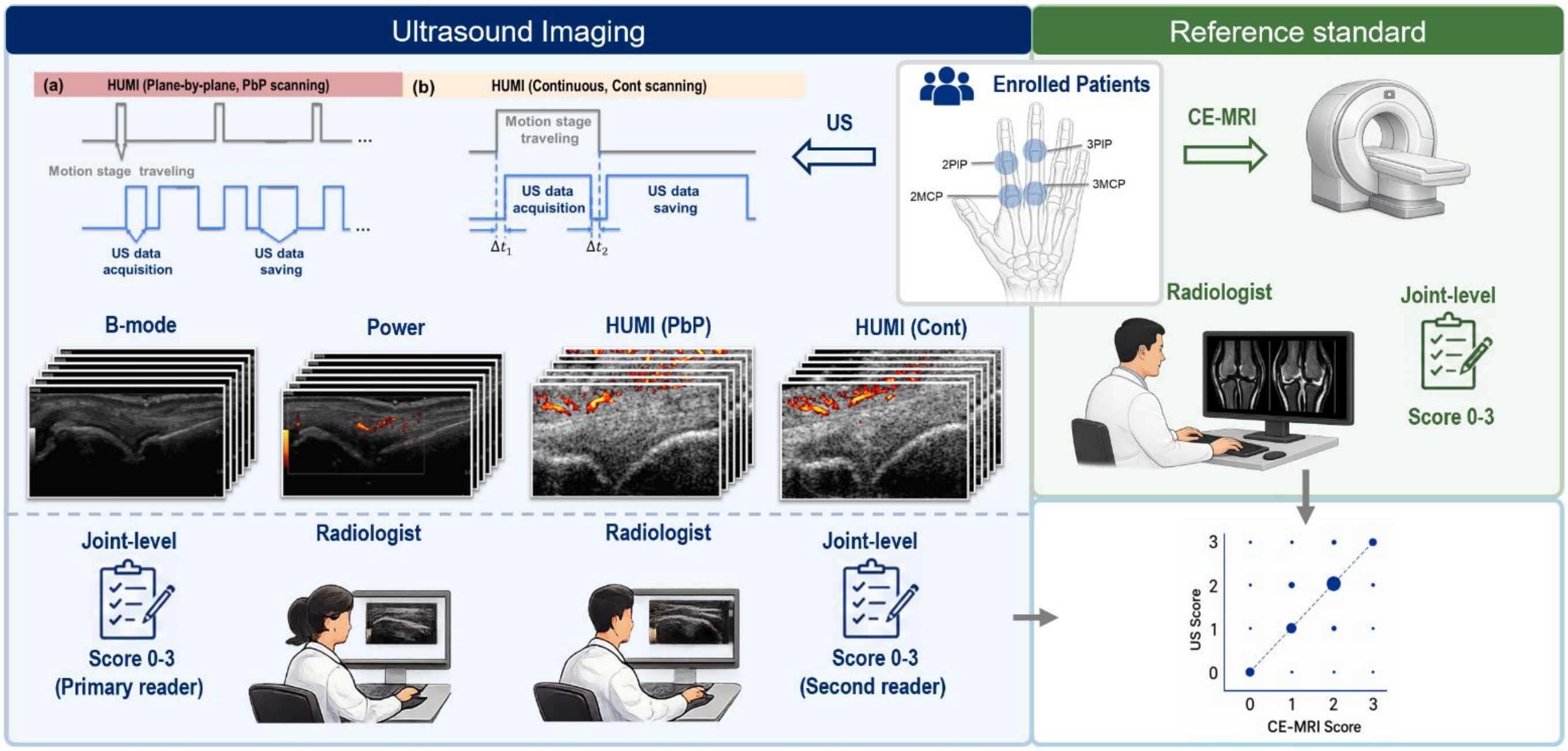

**Figure 3.** Representative ultrasound findings across CE-MRI synovitis grades. Matched examples illustrate slices of (a) PbP HUMI and (b) conventional power Doppler results across CE-MRI synovitis scores 0-3. HUMI showed progressively greater synovial microvascular signal (within the white dotted region) with increasing CE-MRI grade, whereas power Doppler showed lower vascular scores in CE-MRI-positive joints.

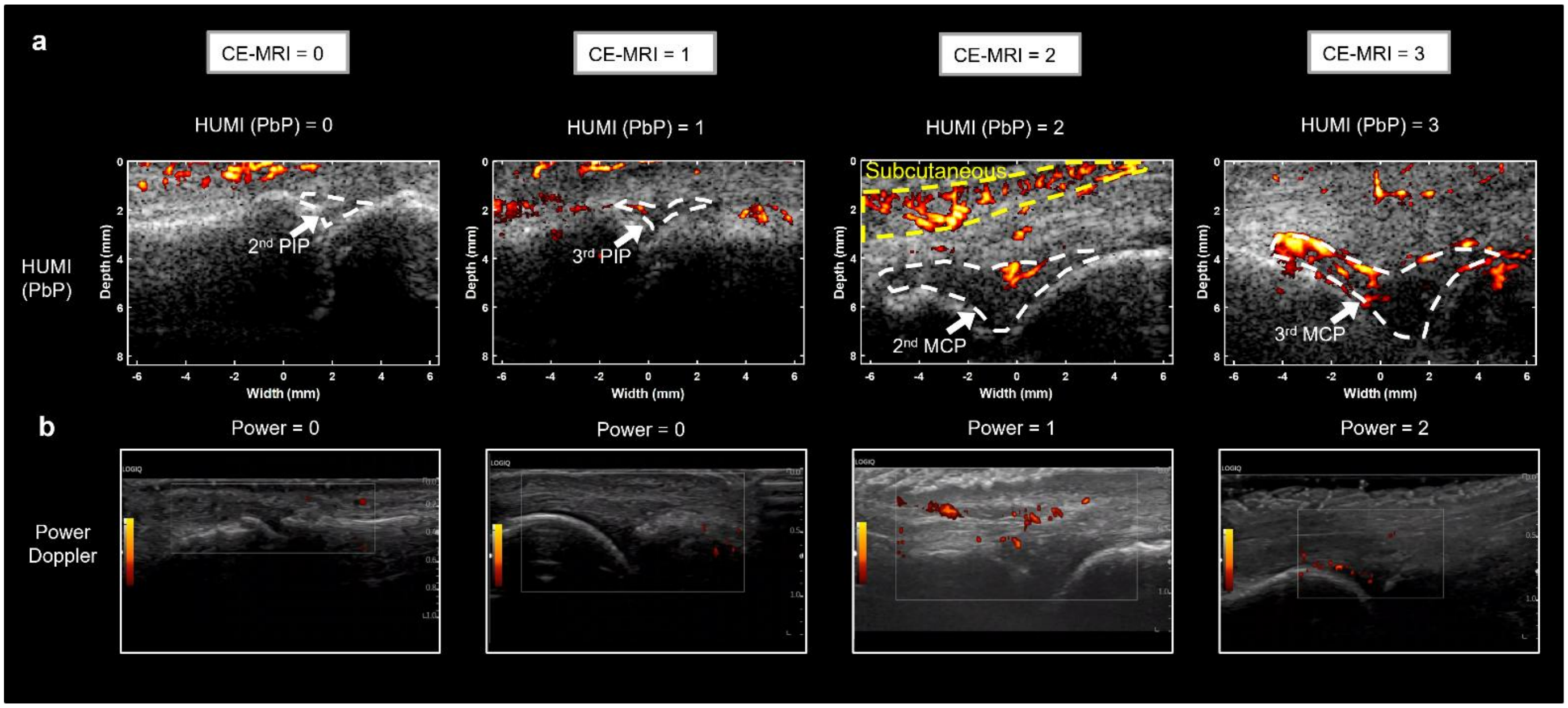

**Figure 4.** Joint-level correlation between ultrasound scores and CE-MRI scores. Violin plots show ultrasound scores stratified by CE-MRI synovitis grade for the primary reader (a) and the second reader (b). Within each reader panel, B-mode, power Doppler, PbP HUMI, and Cont HUMI scores are shown separately. Spearman correlation coefficients ($\rho$) and p values are displayed in each subplot.

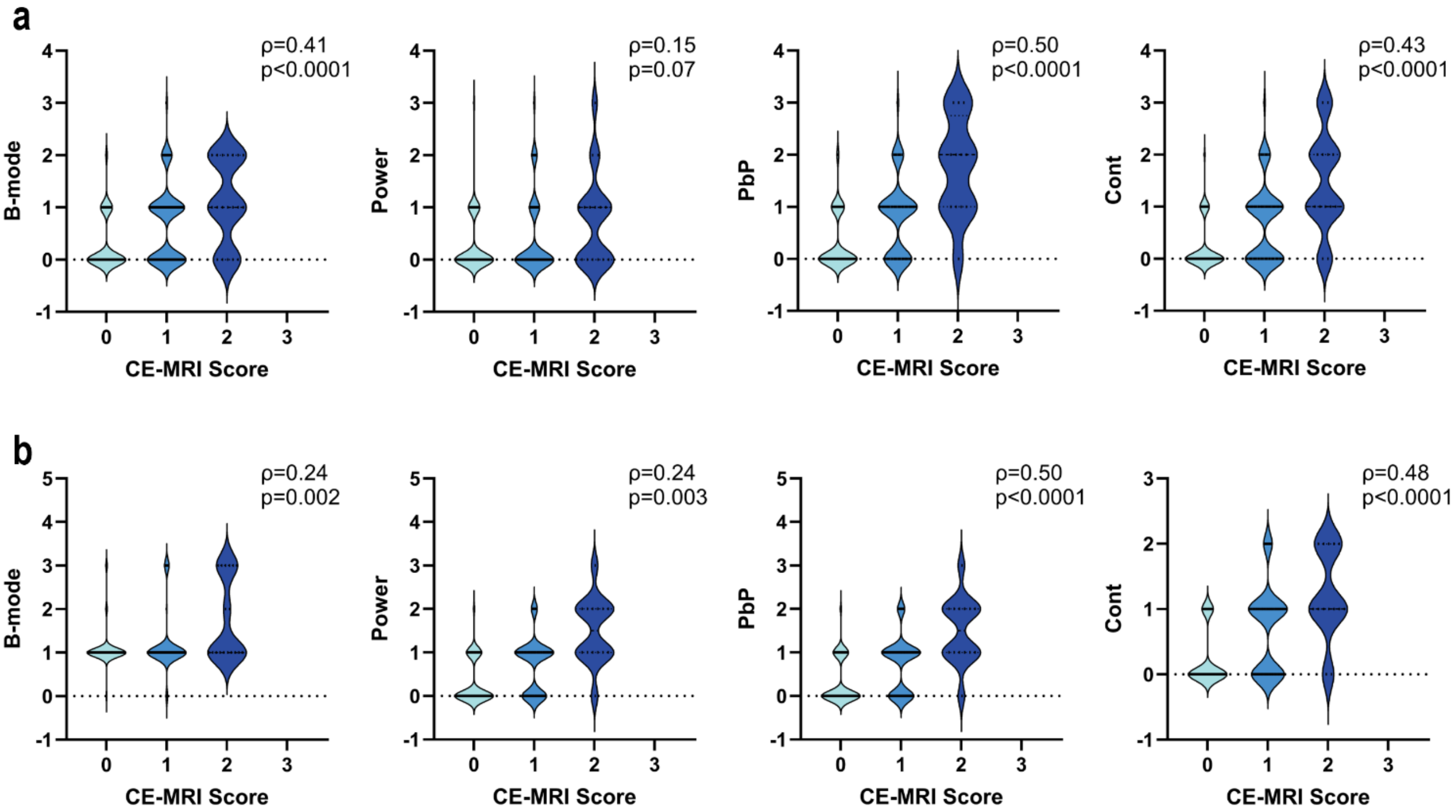

**Figure 5.** Ultrasound scores among CE-MRI-defined synovitis categories. Panels **a** and **b** show results for the primary reader, and panels **c** and **d** show results for the second reader. Panels **a** and **c** compare CE-MRI-negative joints with CE-MRI-positive joints (score 0 vs 1-3), whereas panels **b** and **d** compare minimum-to-mild synovitis with moderate-to-severe synovitis (score 0-1 vs 2-3). Each panel displays B-mode, power Doppler, PbP HUMI, and Cont HUMI scores; asterisks indicate significant differences, and *ns* indicates non-significance.

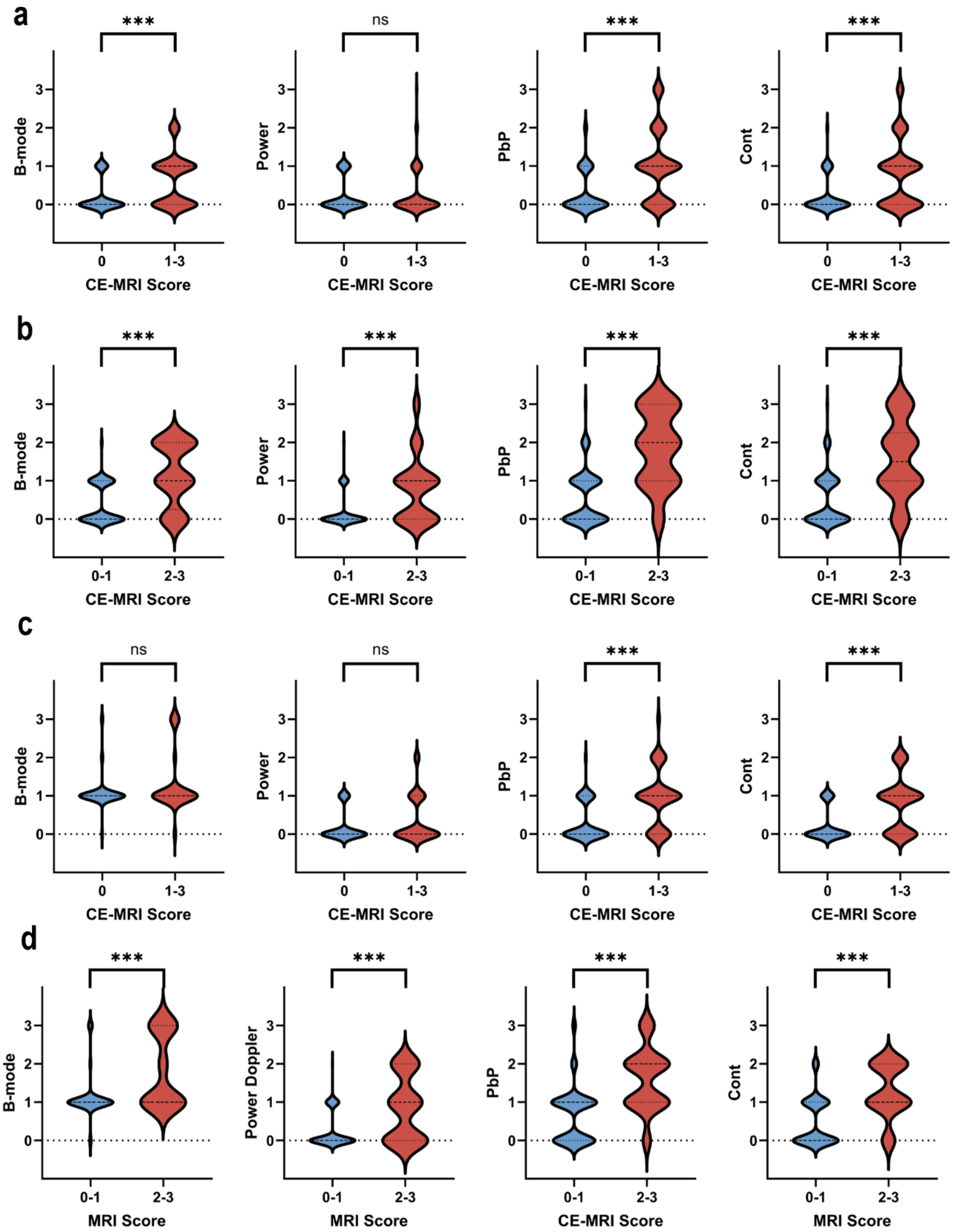

**Figure 6.** ROC analysis for discriminating between CE-MRI-defined synovitis categories. ROC curves are shown separately for the primary reader (**a, b**) and the second reader (**c, d**). Panels **a** and **c** evaluate detection of CE-MRI-positive synovitis (score 1-3), and panels **b** and **d** evaluate the differentiation between minimum-to-mild and moderate-to-severe synovitis (CE-MRI score 0-1 vs 2-3). ROC curves for scores of individual ultrasound modalities and fusion scores are included; AUC values are provided in the figure legends.

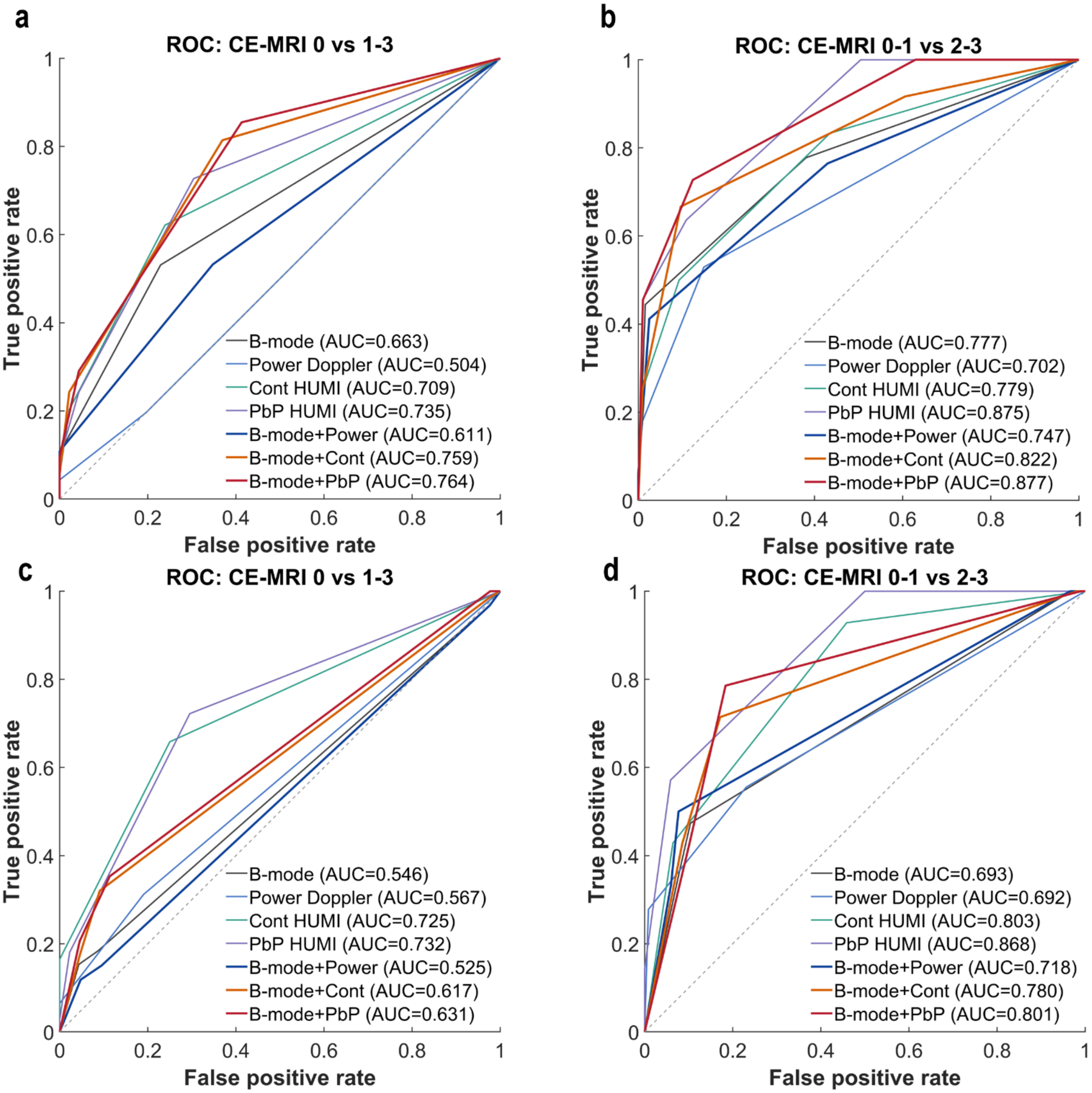

# Table

**Table 1.** Clinical characteristics of the study cohort.

| Section | Characteristic | Value |
| --- | --- | --- |
| **Demographics** | Number of patients | 38 |
| | Age, years, median [IQR] | 57.5 [48.5, 66.0] |
| | Female sex, n (%) | 20 (52.6%) |
| | BMI, kg/m2, median [IQR] | 28.6 [25.1, 34.8] |
| **Clinical Diagnosis** | RA, n (%) | 15 (39.5%) |
| | Inflammatory arthritis, non- RA, n (%) | 6 (15.8%) |
| | Possible / indeterminate inflammatory arthritis, n (%) | 5 (13.2%) |
| | Non-inflammatory, OA, CPPD, or degenerative presentations, n (%) | 12 (31.6%) |
| **Inflammatory labs** | CRP, mg/L, median [IQR] | 3.0 [3.0, 5.7] |
| | ESR, mm/h, median [IQR] | 7.0 [3.5, 13.0] |
| | RF available, n (%) | 22 (57.9%) |
| | RF positive among available, n/N (%) | 1/22 (4.5%) |
| **Imaging** | Interval between ultrasound and CE-MRI, days, median [IQR] | 0.0 [0.0, 0.0] |
| | Patients with at least one CE-MRI-positive target joint, n/N (%) | 34/38 (89.5%) |
| | CE-MRI-positive joints, n/N (%) | 102/152 (67.1%) |
| | CE-MRI synovitis score 0, n/N (%) | 50/152 (32.9%) |
| | CE-MRI synovitis score 1, n/N (%) | 83/152 (54.6%) |
| | CE-MRI synovitis score 2, n/N (%) | 18/152 (11.8%) |
| | CE-MRI synovitis score 3, n/N (%) | 1/152 (0.7%) |

Abbreviations: BMI = body mass index; RA = rheumatoid arthritis; OA = osteoarthritis; CPPD = calcium pyrophosphate deposition disease; CRP = C-reactive protein; ESR = erythrocyte sedimentation rate; RF = rheumatoid factor; CE-MRI = contrast-enhanced magnetic resonance imaging; IQR = interquartile range.